\documentclass[10pt,conference]{IEEEtran}
\usepackage{cite}
\usepackage{amsmath,amssymb,amsfonts}
\usepackage{graphicx}
\usepackage{textcomp}
\usepackage{xcolor}
\usepackage{booktabs}
\usepackage{multirow}
\usepackage[hidelinks]{hyperref}
\usepackage{tcolorbox}
\usepackage{balance}

\definecolor{insightbg}{RGB}{234,241,247}
\definecolor{insightrule}{RGB}{31,78,121}
\newcommand{\insightbox}[2]{%
\begin{tcolorbox}[colback=insightbg,colframe=insightrule,boxrule=0.6pt,arc=1mm,left=3pt,right=3pt,top=2pt,bottom=2pt,before skip=4pt,after skip=4pt]
\textbf{#1} #2
\end{tcolorbox}
}
\newcommand{\tool}{AutoSE}
\newcommand{\spark}{\texttt{spark}}
\newcommand{\craft}{\texttt{craft}}
\newcommand{\forge}{\texttt{forge}}
\newcommand{\mini}{mini-swe-agent}
\newcommand{\oh}{OpenHands}

\begin{document}

\title{AutoSE: A Local-First Software Engineering Agent for Small Open-Weight Models}

\author{\IEEEauthorblockN{Aviral Gupta, Arihant Tripathy, Ch Pavan Harshit, Aneesh Sambu, Karthik Vaidhyanathan}
\IEEEauthorblockA{\textit{Software Engineering Research Center (SERC), IIIT Hyderabad, India}\\
\{aviral.gupta, arihant.tripathy, pavan.harshit, sambu.aneesh\}@research.iiit.ac.in, karthik.vaidhyanathan@iiit.ac.in}
}

\maketitle

\begin{abstract}
LLM-based coding agents can now resolve real repository issues, but they are designed around large hosted models. Developers who cannot share proprietary code, or cannot afford frontier inference, must instead rely on small open-weight models on their own hardware. This setting violates assumptions that current agents make: local runtimes often serve a far smaller context window than the model supports and silently discard the oldest messages, small models emit malformed tool calls, and a model's claim that a task is complete is frequently wrong. We present AutoSE, an open-source tool that developers install with one command and run, through a web dashboard or a terminal, against the models on their own machine. The tool discovers local runtimes by itself, budgets against the context window that the runtime actually serves, routes each request to a workflow whose depth matches the task, accepts completion only when a requirements ledger parsed outside the model confirms it, and keeps every side effect reviewable and reversible. In a benchmark study on 42 recent SWE-rebench tasks with two local models, AutoSE resolved as many tasks as mini-swe-agent and OpenHands. On 20 long-horizon DeepSWE tasks with a larger 27B model, AutoSE passed 29\% of the target tests and the other agents at most 1.9\%, though none resolved a task. Further, a user study with 21 developers running AutoSE with local models on their own computers showed promising results in perceived usefulness and ease of use. \\
\indent Video: \url{https://www.youtube.com/watch?v=q8GSZgaYTmc} \\
\indent Tool: \url{https://autose.dev}
\end{abstract}


\section{Introduction}
\label{sec:intro}

Coding agents let a Large Language Model (LLM) read a repository, edit files, and run commands in a loop until a task is complete~\cite{yao2023react}. Agents such as SWE-agent~\cite{yang2024sweagent} and OpenHands~\cite{wang2025openhands} now resolve a growing share of real GitHub issues~\cite{jimenez2024swebench}. This progress, however, rests largely on frontier models offered by a few hosted providers. Many developers cannot use such services, because their code is proprietary or because frontier inference is too costly. Surveys of developers list concerns about sharing code among the reasons for not adopting AI programming assistants~\cite{liang2024usability}. For these developers, the practical alternative is a small open-weight model served locally by a runtime such as Ollama~\cite{ollama} or llama.cpp~\cite{llamacpp}.

Running an agent on such a model is not a matter of swapping the endpoint. Small models are less reliable at function calling than large ones~\cite{kavathekar2025smallmodels}, and agentic frameworks behave differently, and at a different energy cost, when driven by them~\cite{tripathy2026swenergy}. Local runtimes add problems of their own. Ollama, for example, serves a 4,096-token window by default, whatever the model supports, and an over-long request is not rejected but trimmed from the front, removing the system prompt that carries the tool instructions. In one of our measurements, a 10,125-token request was answered normally after only 2,051 prompt tokens had been read. Finally, LLMs struggle to correct their own reasoning without external feedback~\cite{huang2024selfcorrect}, yet most agents end a run when the model declares the task done. Existing open agents accept local models through OpenAI-compatible endpoints, but they leave these problems to the user.

In this paper, we present \tool{}, an open-source software engineering agent designed for small models on local hardware. Rather than assuming a capable and well-served model, \tool{} measures what the runtime actually provides, scales its workflow to the task, verifies completion outside the model, and keeps the developer in control of every side effect. Its intended users are developers who must keep their code on their own machines, students and researchers without an inference budget, and teams evaluating local models on their own repositories. The specific contributions of this paper are:
\begin{itemize}
    \item \textbf{Tool:} \tool{}, released under Apache~2.0 and publicly available at \url{https://autose.dev} with installers for macOS, Linux and Windows.
    \item \textbf{Benchmark study:} a comparison of \tool{} with \mini{} and \oh{} on 42 recent SWE-rebench tasks under two local models, and on 20 long-horizon DeepSWE tasks under a third.
    \item \textbf{User study:} an evaluation with 21 developers who used \tool{} with local models on their own hardware.
\end{itemize}

\section{Background and Related Work}
\label{sec:background}

\begin{figure*}[t]
\centering
\includegraphics[width=0.95\textwidth]{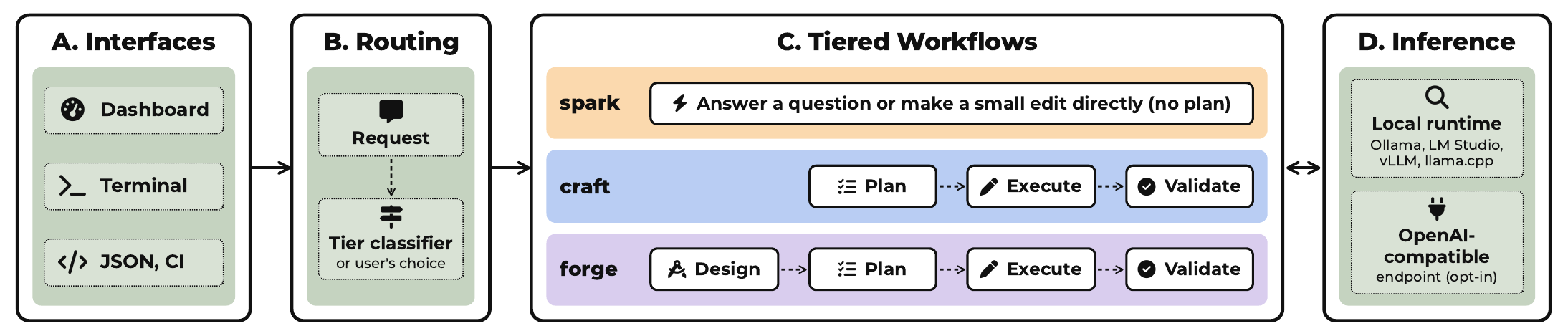}
\caption{Architecture of \tool{}. Every interface (A) drives one session. Each request is routed to a tier (B), whose workflow runs its stages in order (C) against a local model runtime (D).}
\label{fig:arch}
\vspace{-10pt}
\end{figure*}

\textbf{From code assistants to coding agents.} LLMs entered everyday software development as code completion assistants, such as GitHub Copilot, built on models trained on source code~\cite{chen2021codex}. Coding agents go a step further. Instead of suggesting the next lines, the model plans a change, calls tools to search the repository, edit files and run commands, and observes the results in a loop until it judges the task complete~\cite{yao2023react,liu2024agentsurvey}.

\textbf{Agent design.} A consistent finding is that the design of the agent around the model matters, not only the model itself. SWE-agent~\cite{yang2024sweagent} showed that the interface through which a model sees and edits a repository strongly affects its performance. OpenHands~\cite{wang2025openhands} provides a general open platform for building such agents, while \mini{}~\cite{minisweagent} shows that a minimal loop with only a shell can be competitive. Agentless~\cite{xia2025agentless} goes further and replaces the open loop with a fixed localise-repair-validate pipeline. Across these designs, two assumptions are common: the agents are developed and evaluated with frontier models, and a run ends when the model states that the task is done.

\textbf{Small models and local inference.} Open-weight models can be served on a developer's own machine by runtimes such as Ollama~\cite{ollama} and llama.cpp~\cite{llamacpp}, so that no code leaves it. Prior work shows that this setting is harder for agents. Small language models call functions less reliably than large ones~\cite{kavathekar2025smallmodels}, and their effectiveness and energy use in agentic issue resolution vary considerably with the framework that drives them~\cite{tripathy2026swenergy}. LLMs also struggle to correct their own reasoning without external feedback~\cite{huang2024selfcorrect}, which makes a small model's own claim of completion a weak signal. To our knowledge, no existing agent is designed around the constraints of local runtimes and small models, and none has been evaluated in this setting both on a benchmark and with developers on their own hardware.

\section{The AutoSE Tool}
\label{sec:tool}

Fig.~\ref{fig:arch} gives an overview of \tool{}. A web dashboard, a terminal interface and a JSON interface are thin adapters over one session facade. Each design decision taken while building \tool{} is recorded in a decision record that states its context and its consequences; we describe the four that address the challenges of Section~\ref{sec:intro}.

\textbf{Budgeting against the served context window.} \tool{} discovers Ollama, LM Studio, vLLM and llama.cpp without configuration. For each model, it queries the context window the runtime actually serves rather than the model's maximum. All context, including the output reservation, is budgeted against this value. In every round, \tool{} also compares the size of the prompt it sent with the token count the runtime reports, so that a runtime that still trims a request is reported to the user instead of being silently tolerated.

\textbf{Workflow depth proportional to the task.} A single inexpensive model call classifies each request into one of three tiers (Fig.~\ref{fig:arch}C). \spark{} answers a question or makes a small edit directly. \craft{} runs Plan, Execute and Validate stages. \forge{} adds a read-only Design stage for changes that require architectural decisions. Within a session, the automatic tier only increases, so a brief follow-up inside a complex task does not drop the pipeline, while a tier chosen by the user is respected.

\textbf{Completion verified outside the model.} \craft{} and \forge{} follow spec-driven development~\cite{speckit}, in which an explicit specification is written before any code and then guides both the changes and their checks. A small patch is handled by \spark{} and never pays for this step. In the larger tiers, the Plan stage produces a requirements ledger with identifiers (\texttt{R1}, \texttt{R2}, \dots), which every later stage must echo with a status and, during Execute, with supporting evidence. The runner parses this ledger with deterministic code. If Validate claims success while any requirement remains unverified or failed, the runner overrides the claim and loops back, naming the unmet requirements. Stages are also least-privileged: Plan and Validate have no write or edit tool in their schema, so a validator can only report a gap, not conceal it.

\textbf{Developer oversight.} Shell commands and network requests are shown with their actual arguments and execute only after approval. File writes are not gated, since a prompt for every small edit encourages approval without reading. Instead, every write is journalled, so a run ends with a change summary, a diff, and an undo that first verifies that the user has not since edited the file. No step limit ends a run by default, since small models need many steps; the user stops a run instead, keeping its completed stages and undo.

\textbf{Usage and implementation.} A single command installs \tool{} and opens the dashboard, where a user submits a request, follows the plan and its ledger, answers approvals, and reviews or reverts the changes. The JSON interface lets scripts and CI pipelines invoke \tool{}. \tool{} is written in Python (about 27.6K lines, 61 decision records) and tested on Linux, macOS and Windows.

\begin{table}[t]
\centering
\caption{Top: SWE-rebench June 2026 (42 tasks); resolved runs per model and for both models (of 84), the distinct tasks each agent resolved, and how many of those no other agent solved. Bottom: DeepSWE (20 tasks, Qwen3.8 27B, none resolved); fail-to-pass (F2P) tests passed of 1{,}020.}
\label{tab:bench}
\setlength{\tabcolsep}{4pt}
\begin{tabular}{@{}llrrrr@{}}
\toprule
\textbf{Agent} & \textbf{Model} & \textbf{Res.} & \textbf{Both} & \shortstack[r]{\textbf{Distinct}\\\textbf{tasks}} & \shortstack[r]{\textbf{Tasks no other}\\\textbf{agent solved}} \\
\midrule
\multirow{2}{*}{\tool{}} & Gemma\,4 12B & 1 & \multirow{2}{*}{4 (4.8\%)} & \multirow{2}{*}{3} & \multirow{2}{*}{2} \\
                              & Qwen3.5 9B & 3 &                            & & \\
\midrule
\multirow{2}{*}{\mini{}}     & Gemma\,4 12B & 1 & \multirow{2}{*}{6 (7.1\%)} & \multirow{2}{*}{5} & \multirow{2}{*}{3} \\
                              & Qwen3.5 9B & 5 &                            & & \\
\midrule
\multirow{2}{*}{\oh{}}        & Gemma\,4 12B & 1 & \multirow{2}{*}{3 (3.6\%)} & \multirow{2}{*}{2} & \multirow{2}{*}{0} \\
                              & Qwen3.5 9B & 2 &                            & & \\
\bottomrule
\end{tabular}

\medskip
\begin{tabular}{@{}lrrr@{}}
\textbf{DeepSWE} & \textbf{\tool{}} & \textbf{\mini{}} & \textbf{\oh{}} \\
\midrule
F2P tests passed & \textbf{297 (29.1\%)} & 0 (0.0\%) & 19 (1.9\%) \\
Tasks with committed work & \textbf{12} & 1 & 1 \\
\bottomrule
\end{tabular}
\vspace{-10pt}
\end{table}

\section{Evaluation Design}
\label{sec:design}

Following the Goal-Question-Metric approach~\cite{basili1994gqm}, the goal of our evaluation is to \emph{analyze} \tool{} \emph{for the purpose of} evaluation \emph{with respect to} effectiveness and perceived usefulness \emph{from the viewpoint of} developers \emph{in the context of} small open-weight models on local hardware. We derive two research questions.

\textbf{RQ$_1$ (Effectiveness).} \emph{How does \tool{} compare with established open-source agents in resolving real issues when all use the same small local models?} It establishes whether \tool{}'s design costs or gains effectiveness.

\textbf{RQ$_2$ (Developer experience).} \emph{How do developers perceive \tool{} when using it with local models on their own hardware?} The outcome shows where the design supports developers and where it falls short.

\textbf{Benchmark study (RQ$_1$).} We used the June 2026 window of SWE-rebench~\cite{badertdinov2025swerebench}, which collects fresh issues monthly to limit contamination: 42 tasks from 31 repositories in Rust (13), Python (9), Java (8), TypeScript (7) and Go (5). A task is \emph{resolved} when all of its fail-to-pass tests pass. We compared \tool{} 0.2.1 with \mini{} 2.4.6~\cite{minisweagent} and the \oh{} Agent SDK 1.55.1~\cite{wang2025openhands}. To remove model bias, each agent ran with two 4-bit quantised open-weight models from different families, Gemma~4 12B and Qwen3.5 9B, served by llama.cpp with a 128K window and thinking disabled. All runs used the same Harbor harness~\cite{harbor}, task instruction and hardware (one 48\,GB GPU), with a three-hour limit and no step limit, giving $3 \times 2 \times 42 = 252$ runs. We also ran the three agents on 20 of the 113 DeepSWE tasks\footnote{\url{https://deepswe.datacurve.ai}}, which ask for whole features and grade only committed changes, with \tool{} 0.2.5, Qwen3.8 27B (4-bit), and DeepSWE's instruction and three-hour limit.

\textbf{User study (RQ$_2$).} Twenty-one students from the Autonomous Software Engineering course at IIIT Hyderabad\footnote{\url{https://karthikv1392.github.io/autose_course/}} took part: 11 undergraduate, 9 master's and 1 doctoral. Fifteen used coding agents daily, but fourteen had never used a local model for coding. Each participant installed \tool{} on their own computer, chose a local model (1B to 31B parameters; 15 of the 19 who reported a size used 9B or less), and attempted a task on a repository of their own whose acceptance criteria they fixed beforehand. A questionnaire then recorded task complexity and outcome, the number of interventions, agreement with eight statements on a five-point Likert scale, and an open-ended feedback.

\section{Results}
\label{sec:results}

\subsection{Effectiveness (RQ$_1$)}

Table~\ref{tab:bench} shows that all three agents resolved few tasks with small local models. Across 252 runs there were 13 resolutions, only 7 of the 42 tasks were resolved by any agent, and no Java or Go task was resolved. \tool{} resolved 4 of 84 runs (95\% Wilson interval 1.9--11.6\%), compared with 6 for \mini{} (3.3--14.7\%) and 3 for \oh{} (1.2--10.0\%). The intervals overlap widely, so the agents cannot be ranked. The agents also succeeded on different tasks (last two columns): two of the seven resolved tasks were resolved only by \tool{}, one of them under both models, and three only by \mini{}.

On DeepSWE (Table~\ref{tab:bench}, bottom), \tool{} passed by far the most fail-to-pass tests, largely because it committed its work in 12 tasks and the others in one each. No agent resolved a task; most runs hit the time limit.

\insightbox{Answer to RQ$_1$:}{With the same small local models, \tool{} resolves as many tasks as established agents, within noise, and resolves tasks that they do not. On the harder DeepSWE tasks, \tool{} passed 29\% of the target tests and the others at most 1.9\%, though none resolved a task.}

\subsection{Developer Experience (RQ$_2$)}

\begin{figure}[t]
\centering
\includegraphics[width=\linewidth]{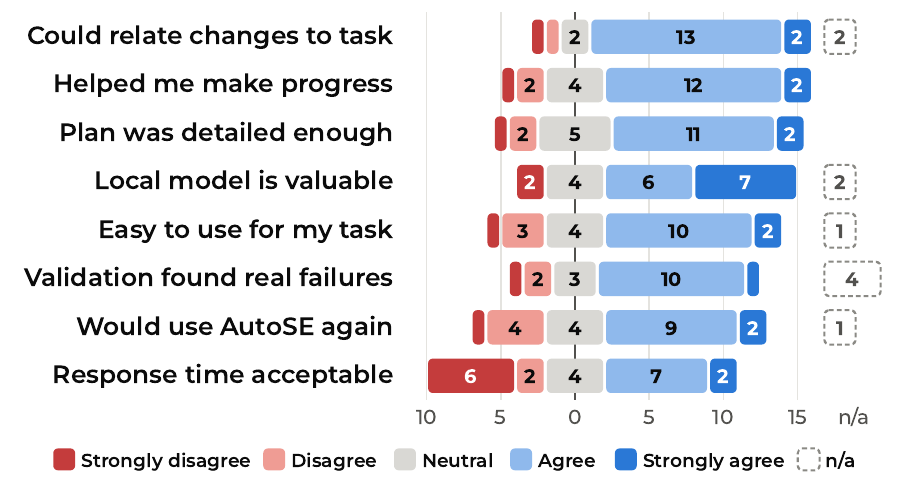}
\caption{Agreement with eight statements about \tool{} (21 participants; bar lengths are numbers of participants). Answers of ``unable to judge'' (n/a) are shown apart on the right.}
\label{fig:likert}
\vspace{-10pt}
\end{figure}

Participants rated their tasks as very low (1), low (7), moderate (10) or high (3) in complexity. Five completed their task, seven completed it in part, six did not complete it, and three could not start it because of a tool or environment issue. The amount of steering varied: 9 of the 19 who recalled intervened at most once, while 4 intervened more than three times. Fig.~\ref{fig:likert} summarises the ratings. Fifteen participants could relate the changes to their task, fourteen agreed that \tool{} helped them make progress, thirteen each found the plan detailed enough to guide the work and valued working with a local model, and twelve found \tool{} easy to use. Four could not judge the validation stage, which runs only in \craft{} and \forge{}. Response time divided participants the most: eight found it unacceptable and nine acceptable. Four reported their laptop slowing down, hanging or crashing, and two stopped runs after more than an hour, while two others found \tool{} faster than they expected. Eleven would use \tool{} again and five would not. In open feedback, four participants mentioned the effort of setting up a local model, three asked for clearer progress information, and two reported that their small model often called tools incorrectly.

\insightbox{Answer to RQ$_2$:}{Developers valued \tool{}'s reviewable changes, plans and local execution, but local inference on personal laptops was too slow for many tasks.}

\section{Discussion}
\label{sec:discussion}

\textbf{Interpretation of results.} With small local models, three agents of very different design resolved between 3 and 6 of 84 runs. This suggests that the model, not the agent, sets the ceiling in this setting, and that an agent should also be judged by how it behaves when the model fails: whether failures are reported, completion claims can be checked, and changes can be undone. These properties have a cost. The staged workflow that participants valued for its plans and reviewable changes is also what made \tool{} slow, and on a laptop time is scarce. Finally, several failures came from the serving stack, not the agent, so a local-first agent must treat the runtime as unreliable and measure what it actually serves.

\textbf{Implications.} For practitioners, an agent's safeguards matter more than its resolution rate with small models, and staged workflows should be reserved for tasks that need them. For researchers, evaluations with small models should report how runs end, and treat the serving stack as an experimental factor.

\textbf{Threats to validity.} Regarding \textbf{construct validity}, resolution is measured only by the task's tests. Regarding \textbf{external validity}, we used three models, one SWE-rebench window, a 20-task subset of DeepSWE and one runtime, and the participants were students in our own course, which may bias their responses. Finally, regarding \textbf{conclusion validity}, each task was run once and the study is small, so we report intervals and counts, not rankings. One participant rated seven of the eight statements ``strongly disagree'' while writing only positive comments, which suggests a reversed scale; we report this response as given.

\section{Conclusion and Future Work}
\label{sec:conclusion}

We presented \tool{}, a local-first software engineering agent that budgets against the served context window, verifies completion outside the model, and keeps side effects under the developer's control. It resolved as many SWE-rebench tasks as established agents under the same local models, and developers valued its plans and reviewable changes. Most of our participants had never used a local model for coding, yet they installed \tool{} on their own laptops with one command and worked on their own repositories, with models as small as 1B parameters. We see this as a step towards democratising coding agents: making them accessible and usable for anyone with a machine, without a subscription and without code leaving it. In future work, we plan to reduce the cost of validation, report progress during long runs, and recover from malformed tool calls across runtimes.

\textbf{Availability.} \tool{} is publicly available at \url{https://autose.dev}; its source code is at \url{https://github.com/AutoSE-Labs/autose}. Benchmark trajectories, scripts and anonymised questionnaire data are at \url{https://doi.org/10.5281/zenodo.23611457}.

\textbf{Acknowledgment.} This research was funded by the ANRF Prime Minister Early Career Research Grant (ANRF/ECRG/2024/003379/ENS). We also thank the study participants for their time and feedback.

\textbf{Declaration of LLM use.} In compliance with the \textbf{ACM Policy on Authorship} (\url{https://www.acm.org/publications/policies/new-acm-policy-on-authorship}), the authors disclose the use of generative AI tools to assist with code generation and completion during the software development phase of the tool and the study. Every piece of AI-generated or modified code was rigorously reviewed, and verified by the authors before integration.

\balance
\bibliographystyle{IEEEtran}
\bibliography{references}

@inproceedings{jimenez2024swebench,
  author    = {Carlos E. Jimenez and John Yang and Alexander Wettig and others},
  title     = {{SWE}-bench: Can Language Models Resolve Real-world {GitHub} Issues?},
  booktitle = {International Conference on Learning Representations (ICLR)},
  year      = {2024}
}

@inproceedings{yang2024sweagent,
  author    = {John Yang and Carlos E. Jimenez and Alexander Wettig and others},
  title     = {{SWE}-agent: Agent-Computer Interfaces Enable Automated Software Engineering},
  booktitle = {Advances in Neural Information Processing Systems (NeurIPS)},
  year      = {2024}
}

@inproceedings{wang2025openhands,
  author    = {Xingyao Wang and Boxuan Li and Yufan Song and others},
  title     = {{OpenHands}: An Open Platform for {AI} Software Developers as Generalist Agents},
  booktitle = {International Conference on Learning Representations (ICLR)},
  year      = {2025}
}

@misc{minisweagent,
  author       = {{SWE-agent team}},
  title        = {mini-swe-agent},
  howpublished = {\url{https://github.com/SWE-agent/mini-swe-agent}},
  note         = {Version 2.4.6},
  year         = {2026}
}

@article{badertdinov2025swerebench,
  author  = {Ibragim Badertdinov and Alexander Golubev and Maksim Nekrashevich and others},
  title   = {{SWE-rebench}: An Automated Pipeline for Task Collection and Decontaminated Evaluation of Software Engineering Agents},
  journal = {arXiv preprint arXiv:2505.20411},
  year    = {2025}
}

@inproceedings{xia2025agentless,
  author    = {Chunqiu Steven Xia and Yinlin Deng and Soren Dunn and Lingming Zhang},
  title     = {Demystifying {LLM}-Based Software Engineering Agents},
  booktitle = {Proceedings of the ACM on Software Engineering (FSE)},
  year      = {2025}
}

@inproceedings{yao2023react,
  author    = {Shunyu Yao and Jeffrey Zhao and Dian Yu and others},
  title     = {{ReAct}: Synergizing Reasoning and Acting in Language Models},
  booktitle = {International Conference on Learning Representations (ICLR)},
  year      = {2023}
}

@inproceedings{liang2024usability,
  author    = {Jenny T. Liang and Chenyang Yang and Brad A. Myers},
  title     = {A Large-Scale Survey on the Usability of {AI} Programming Assistants: Successes and Challenges},
  booktitle = {Proceedings of the IEEE/ACM 46th International Conference on Software Engineering (ICSE)},
  year      = {2024}
}

@misc{ollama,
  title        = {Ollama},
  howpublished = {\url{https://ollama.com}},
  year         = {2026}
}

@misc{llamacpp,
  title        = {llama.cpp: {LLM} inference in {C/C++}},
  howpublished = {\url{https://github.com/ggml-org/llama.cpp}},
  year         = {2026}
}

@misc{harbor,
  title        = {Harbor},
  howpublished = {\url{https://github.com/laude-institute/harbor}},
  note         = {Version 0.24.0},
  year         = {2026}
}

@inproceedings{kavathekar2025smallmodels,
  author    = {Ishan Kavathekar and Raghav Donakanti and Ponnurangam Kumaraguru and Karthik Vaidhyanathan},
  title     = {Small Models, Big Tasks: An Exploratory Empirical Study on Small Language Models for Function Calling},
  booktitle = {Proceedings of the 29th International Conference on Evaluation and Assessment in Software Engineering (EASE)},
  year      = {2025},
  doi       = {10.1145/3756681.3757001}
}

@inproceedings{tripathy2026swenergy,
  author    = {Arihant Tripathy and Ch Pavan Harshit and Karthik Vaidhyanathan},
  title     = {{SWEnergy}: An Empirical Study on Energy Efficiency in Agentic Issue Resolution Frameworks with {SLMs}},
  booktitle = {Proceedings of the International Workshop on Agentic Engineering (AGENT), co-located with ICSE},
  year      = {2026},
  doi       = {10.1145/3786167.3788406}
}

@inproceedings{huang2024selfcorrect,
  author    = {Jie Huang and Xinyun Chen and Swaroop Mishra and others},
  title     = {Large Language Models Cannot Self-Correct Reasoning Yet},
  booktitle = {International Conference on Learning Representations (ICLR)},
  year      = {2024}
}

@incollection{basili1994gqm,
  author    = {Victor R. Basili and Gianluigi Caldiera and H. Dieter Rombach},
  title     = {The Goal Question Metric Approach},
  booktitle = {Encyclopedia of Software Engineering},
  publisher = {Wiley},
  pages     = {528--532},
  year      = {1994}
}

@article{chen2021codex,
  author  = {Mark Chen and Jerry Tworek and Heewoo Jun and others},
  title   = {Evaluating Large Language Models Trained on Code},
  journal = {arXiv preprint arXiv:2107.03374},
  year    = {2021}
}

@article{liu2024agentsurvey,
  author  = {Junwei Liu and Kaixin Wang and Yixuan Chen and others},
  title   = {Large Language Model-Based Agents for Software Engineering: A Survey},
  journal = {arXiv preprint arXiv:2409.02977},
  year    = {2024}
}

@misc{speckit,
  title        = {Spec Kit: Toolkit for Spec-Driven Development},
  howpublished = {\url{https://github.com/github/spec-kit}},
  year         = {2025}
}

\end{document}